\documentclass[letterpaper,twocolumn,10pt]{article}
\usepackage{usenix2019_v3}
\usepackage{booktabs}
\usepackage{array}
\newcolumntype{L}[1]{>{\raggedright\arraybackslash}p{#1}}
\usepackage{tikz}
\usetikzlibrary{decorations.pathreplacing,arrows.meta}

\newcommand{\code}[1]{\texttt{\detokenize{#1}}}
\newcommand{\seqcall}[5][]{\draw[->] (#2,#4) --
  node[above=0.5pt,fill=white,inner xsep=1pt,inner ysep=0.5pt,#1]{#5} (#3,#4);}

\begin{document}

\date{}

\title{\Large \bf Decoupling the Unix Dynamic Linker from the C Library}

\author{
{\rm Rui Ueyama}\\
The University of Tokyo\\
{\rm\normalsize ruiu@is.s.u-tokyo.ac.jp}
\and
{\rm Takahiro Shinagawa}\\
The University of Tokyo\\
{\rm\normalsize shina@is.s.u-tokyo.ac.jp}
}

\maketitle

\begin{abstract}

The loader, or dynamic linker, builds a process's memory image before
the program runs. Its work includes mapping shared libraries into
memory, resolving symbols and applying relocations. On Unix-like
systems, the loader is
tightly coupled with the C library. A program that uses a loader of
its own must therefore also bring its own libc in place of the system's,
which is too great a maintenance burden for most developers.
This holds back innovation in the loader.

This paper shows that the loader and libc can be separated. We define a
small public interface between them. In it, the loader owns loading,
linking and thread-local storage, and libc owns everything else.
We reorganize glibc, musl and FreeBSD's
libc around the interface without changing their ABIs and validate
them with their own test suites. To demonstrate what the separation
enables, we write a loader from scratch that works with all three C
libraries. We add three features to it, such as performing a
whole-program analysis at load time to strengthen control-flow
protection. Each needs only a small change to the loader and none
to libc. With this separation,
loader ideas that required changing libc
for everyone can now be explored by anyone in their own programs.
\end{abstract}

\section{Introduction}

When a dynamically linked program is executed on a Unix-like system, the
kernel maps it into memory together with a small program called the
\textit{loader}. The loader runs first and builds the memory image of
the process before jumping to the program's entry point.
It loads the shared libraries that the program needs,
resolves symbols, applies relocations, sets up storage for
thread-local variables and runs the shared libraries' initializers. A
system typically has only one loader, such as
\code{/lib64/ld-linux-x86-64.so.2}, which all programs on the system
share. The loader is also called the \textit{dynamic linker}.

The loader is developed together with libc. For instance,
building GNU libc (glibc)~\cite{glibc} from source produces two binary files:
ld.so, which contains the loader, and
libc.so, which contains the rest of the C runtime.\footnote{The actual
file names vary by architecture and C library, such as
\code{ld-linux-x86-64.so.2} and \code{libc.so.6} for glibc on x86-64. We
refer to them generically as ld.so and libc.so.} The two
call each other through private interfaces and access each other's
internal data structures, so ld.so is not guaranteed to work
with a different version of libc.so.
musl~\cite{musl}, another popular libc, does not even separate the
files. The loader and libc are both in libc.so, and ld.so
is just a symbolic link to it.

This tight coupling makes program loading hard to customize. An
application that ships a customized ld.so has to ship the matching
libc.so as well, and that libc.so has to be at least as new as the libc
of every system that the application supports
(\S\ref{sec:motivation}). Its developers therefore have to keep porting
their loader changes to each new libc release. That is too heavy a
burden for anyone who only wants to customize the loader for their
application.

This in turn holds back innovation in the loader. Developers and
researchers have proposed many improvements to the
loader~\cite{zussman26bpffault,ren22ifed,zakaria25matr,meeks05bdirect},
but few have gone beyond prototypes. Because the loader in practice
cannot be changed for a single application, it is hard to deploy such a
prototype in production to prove that it is useful and reliable. At the
same time, it is hard to get an unproven feature into a libc that
nearly every program depends on. Improvements to the loader are thus caught in a
chicken-and-egg problem.

This paper presents a design in which the loader can be customized
without changing libc.
We separate the two into independent components that work together
through a small, well-defined interface. The main design question is
where to draw the line. We want an interface that is simple, stable and
neutral to any libc. The line is not obvious, mainly because of
\code{dlopen} and thread-local storage (TLS). At startup, the loader loads shared
libraries into memory and lays out thread-local variables for the
initial thread. Both continue after the program starts, because
\code{dlopen} lets the program load more libraries at runtime and each new thread
needs its own set of thread-local variables. This work could be left to libc.
We found, however,
that libc then has to duplicate the loader's code and share more data with the loader,
which makes the interface larger rather than smaller. We therefore keep
this work in the loader and have libc call it. In our design, the
loader owns loading, linking and TLS, and libc owns everything else. We
describe this design and the alternatives that we
considered in \S\ref{sec:design}.

With this interface, developers and researchers can write their own
loaders, install them beside the system's loader or link them
statically into their programs, and use a common libc.so.
They can do so today with our modified glibc. Once the system's libc
adopts the interface, they can use it instead of our fork.

To show what the separation of the loader and libc enables, we implement three features in
\textit{lode}, a loader of our own (\S\ref{sec:custom}): loading shared libraries embedded in the program's
executable, performing a whole-program analysis at load time to remove
unnecessary landing pads for indirect branch tracking, and deferring
relocations to page faults.
Each needs only a small change to the loader and none to libc.

The contributions of this paper are as follows:
\begin{itemize}
\item We separate the loader from libc with a small interface, and
  explain where we draw the line and why (\S\ref{sec:design}).
\item We reorganize glibc, musl and FreeBSD's libc around the
  interface without changing their ABIs. Their own test suites give the
  same results as on the unmodified libraries.
  This shows that the interface is not specific to a particular libc (\S\ref{sec:libcs}).
\item We demonstrate, with three case studies, that loading can be
  customized for each application without changing libc (\S\ref{sec:custom}).
\end{itemize}

\section{Why Tight Coupling Is a Problem}
\label{sec:coupling}

This section explains why it is hard to change the loader for a single
application. We then show that, as a consequence, even a small change
to the system's loader can take years to reach users.

\subsection{Replacing the loader means replacing libc}
\label{sec:motivation}

C libraries such as glibc and musl provide compatible source-level
interfaces, but their ABIs differ. For example, \code{pthread_mutex_t}
is 48 bytes in glibc and 40 bytes in musl on some architectures.
If a program built with musl's header files called glibc's
\code{pthread_mutex_init}, the function would write past
the end of the mutex and corrupt the memory that follows it.
Dependencies like this tie each executable or shared library to
a particular libc's ABI.
This dependency does not stay within one file, because the executable
and its libraries pass objects created by libc to one another, such as
a buffer allocated with \code{malloc} or a stream opened with
\code{fopen}. Only the libc that created such an object can handle it,
so a process can have only one libc in its memory image.

This is why a Linux distribution is based on a single libc. On a
glibc-based distribution such as Ubuntu, every program and library is
built against glibc, and on a musl-based one such as
Alpine~\cite{alpine}, against musl. A program built for one
generally does not run on the other. A developer can still build a
program against glibc on Alpine, for example, but then has to build every library
that the program uses against glibc as well, and remains responsible
for updating them. This amounts to maintaining a glibc-based
distribution of one's own for the sake of a single program.

The version of the libc matters as well. An executable or a shared
library is guaranteed to work with the same or a newer version of the
libc it was built against, but not with an older one, which may lack
functions that it depends on.

Recall that ld.so is guaranteed to work only with the libc.so of the
same version. An application that customizes ld.so therefore has to
bundle the matching libc.so, unless the system's libc happens to be
exactly the same version. The application also uses the system's
libraries, which were built against the system's libc. For them to
work, the bundled libc.so must be at least as new as the libc of every
system that the application supports.

Taken together, these constraints mean that a developer who only wants
to build an application with a custom loader has to follow the
development of libc and keep porting the loader changes to each version
that a supported system adopts.
glibc, for example, is released every six months. Keeping up is
not impossible, but few application developers can afford it. Indeed,
we know of no application that bundles its own fork of libc on any
major Linux distribution.

\subsection{Changing the system's loader takes years}
\label{sec:cost}

Because an application cannot in practice replace the loader,
a new loader feature becomes available
only through the system's libc. The feature has to be accepted by the
maintainers of the C library, released and then installed on every
system on which the application runs. Each of these steps can take
years, and the feature may never be accepted in the first place.

RELR shows how long these steps can take. It is a compact format for
the table of relative relocations, which lists the pointers in a file
that the loader has to fix up at load time (\S\ref{sec:pic}).
The original 2017 proposal~\cite{chaudhry17relr} reported that RELR
reduced the size of the Chrome executable by 9\%.
The LLVM lld linker~\cite{lld} gained experimental support for
generating RELR in 2018~\cite{lld-7-release-notes}, but glibc did not
support it until version~2.36, released in 2022~\cite{glibc-news}.
Even then, it did not become
usable right away. Linux distributions generally do not
upgrade glibc to a newer version within a release, so applications had
to wait for a distribution that includes glibc~2.36 or later. The first
long-term support (LTS) release of Ubuntu that does so was 24.04,
released in 2024. RELR thus took more than six years to become
usable on an Ubuntu LTS.

The delay was not due to the difficulty of implementation. Besides
tests and build scripts, the patches that added RELR support to glibc
contain about 110 lines of code. What
takes time is reaching consensus: questions such as which format is best and how
it should be implemented have to be discussed and decided. Binaries
that run with one version of glibc have to keep running with later
versions, so a format cannot change or be removed once glibc has
adopted it. Releasing a format that later proves to be suboptimal must
be avoided as far as possible. glibc therefore has to be conservative
about such decisions.

Where this constraint does not exist, RELR was adopted sooner. Those who
control an entire system can rebuild all the binaries on the system and
ship them with a new set of system libraries, so they can change or
remove a feature at any time. ChromeOS added RELR to its fork of glibc
in 2018, and
Android and Fuchsia, which have C libraries of their own, had adopted
it by 2021~\cite{maskray21relr}.

Some features are not accepted at all. One example is a function that
loads a library from memory or from a file descriptor, instead of from
a file path. FreeBSD provides one, \code{fdlopen}, which takes a file
descriptor. For glibc, such a function has been requested since
2010~\cite{glibc-bz11767}, and patches that implement one were proposed
in 2023~\cite{sergeev23dlmem}, but glibc still has none.

New ideas are hard even to try. Researchers have proposed various
techniques to improve program
loading~\cite{zussman26bpffault,ren22ifed,zakaria25matr}, and each of
their prototypes is a modification of a particular version of a C
library. To try one, a developer has to build that C library. If the
system libraries do not work with it (\S\ref{sec:motivation}), every
library that the application uses has to be rebuilt against it as well.
Only then can the developer run the application with the experimental
loader. Few developers make this effort, so new ideas often remain
unproven, and an unproven feature is harder to get accepted.

The system's loader has good reasons to change slowly. The problem is
that it is the only loader that an application can use in practice.
Our goal is therefore to separate the loader from libc, so that an
application can bring its own loader and still use the system's libc.
A new feature can then be added for a single application and proven
there, without first reaching consensus on it.

\section{Executable and Linkable Format}
\label{sec:background}

The Executable and Linkable Format (ELF)~\cite{gabi} is the file format
for executables and shared libraries on most Unix-like systems,
including Linux. This
section introduces the parts of ELF that later sections rely on and
describes what the loader does with them.

\subsection{Segments and sections}
\label{sec:elf}

The kernel and the loader view an ELF file as a set of
\textit{segments}. A program header table near the start of the file
gives the type, file offset, address and size of each segment. A
loadable segment (of type \code{PT_LOAD}) is a contiguous range of the
file that is mapped into memory. Text, read-only data and writable data
usually go into separate loadable segments because they need different
memory protection. Other types of segments are not mapped on their own
but mark a range within the loadable ones. For example,
\code{PT_INTERP} marks the path of the executable's loader, and
\code{PT_DYNAMIC} marks the dynamic table, which holds the information
that the loader needs for dynamic linking (\S\ref{sec:dynlink}).

An ELF file usually contains \textit{sections} as well. Compilers and
linkers organize code and data into sections, which have names such as
\code{.text} or \code{.data}. Contrary to a common misconception, the
kernel and the loader ignore the section table completely and recognize
only segments, which have no names. Sections and segments are
orthogonal in the format; the section table and the program header
table each describe ranges of the file without referring to the other.
In practice, however, the linker groups sections with the same memory
protection and covers each group with
one segment, so a segment contains several sections.

\subsection{Dynamic linking}
\label{sec:dynlink}

The code and data of a dynamically linked program are scattered over
multiple ELF files. For example, if an executable calls \code{printf},
the function's machine code is not in the executable itself but in libc.so.
The loader is responsible for loading all the shared libraries that the
executable depends on and stitching them together in memory, so that
cross-file references point to the correct addresses. This process is
called \textit{dynamic linking}.

An ELF file contains several pieces of data for dynamic linking. The
\code{DT_NEEDED} entries in the dynamic table list the names of the
shared libraries that the file depends on, so the loader can find every library by
following them from the executable. The \textit{dynamic symbol table}
contains the symbols that the file defines as well as those that it
uses. For example, \code{printf} appears in the table of libc.so
as a defined symbol and in that of the executable as an undefined one.

The loader resolves cross-file references by applying
\textit{relocations}, listed in each file's \textit{relocation table}.
A relocation specifies a location, a symbol and a type. To apply a relocation, the loader looks
up the definition of the symbol, computes a value from its address in
the way that the type specifies, and writes the value to the location.
For instance, for a relocation in the executable that refers to
\code{printf}, the loader finds the definition in libc.so and writes its
address to the location.

\subsection{Relative relocations}
\label{sec:pic}

Each process has its own address space, so an executable can be linked
on the assumption that it is loaded at a fixed address. A shared
library, however, cannot, because it might collide with the executable
or another library loaded into the same process. Shared libraries are
therefore built as position-independent code (PIC), which
can be loaded at an arbitrary address.
Today, most Linux distributions make even
executables position-independent to enable address space layout
randomization (ASLR).

The linker lays out a position-independent file as if it were loaded at
address zero. When the file is loaded, each segment is mapped at its
address plus a base address chosen for the file. Since all segments are
shifted by the same amount, relative addresses within the file stay the
same, and machine instructions can reach the rest of their own file with
PC-relative addressing. Absolute addresses, however, are not known until
load time. The data segments may contain pointers to functions and
variables in the same file, such as the entries of a C++ vtable. The
linker records the location of each such pointer as a
\textit{relative relocation}. A relative relocation names no
symbol, and the loader applies it just by adding the base address to the
pointer.

\subsection{GOT and PLT}
\label{sec:got}

Although relocations can fix up not only data but machine instructions,
we generally do not want to mutate text segments after loading.
Processes that execute the same file normally share the physical pages
of its text segments. But writing even a single byte to a shared page
forces the kernel to copy the entire page.
Fixing up call instructions directly would therefore require a private
copy of every page containing a call to an external function. Since
such calls are everywhere, the kernel would end up copying almost all
pages of the text segments, increasing memory usage and slowing down
process startup.

As with many other problems in computer science, we avoid text
relocations with one more level of indirection. We use two tables, the
Global Offset Table (GOT) and the Procedure Linkage Table (PLT), to
refer to external variables and functions.
The GOT is a table of
pointer-sized values. To access an external variable, machine code first loads the
variable's address from a GOT entry and then dereferences it. The PLT is
used for function calls. It contains stubs of machine code, each
of which reads a function's address from a GOT entry and jumps to that
address. A function call that may branch to another ELF file uses a PLT
entry as its branch target. Because the GOT and the PLT are referenced
with PC-relative addressing within the file, the loader relocates only
the GOT and leaves the text segments untouched.

This indirection also allows the loader to defer the symbol lookup of a
function until the function is first called. With \textit{lazy binding},
a function's GOT entry initially points to code that enters the symbol
resolver. On the first call, the resolver finds the function's
definition and writes its address into the entry before jumping there,
so that subsequent calls go directly to the function.

\subsection{Thread-local variables}
\label{sec:tlv}

\begin{figure}[t]
\centering
\begin{tikzpicture}[x=1mm,y=-1mm,font=\small,>={Stealth[scale=1.1]}]
  \def\h{6.5}
  \draw (0,0) rectangle (38,\h);      \node at (19,0.5*\h) {\code{struct pthread}};
  \draw (0,\h) rectangle (38,2*\h);   \node at (19,1.5*\h) {executable's TLS block};
  \draw (0,2*\h) rectangle (38,3*\h); \node at (19,2.5*\h) {\code{libfoo.so}'s TLS block};
  \draw (0,3*\h) rectangle (38,4*\h); \node at (19,3.5*\h) {\code{libbar.so}'s TLS block};
  \draw[->] (-9,\h-0.5) node[left,font=\small] {TP} -- (0,\h-0.5);
  \draw (0,4*\h+5) rectangle (38,5*\h+5);
  \node at (19,4.5*\h+5) {\code{libbaz.so}'s TLS block};
  \foreach \x in {45,49.5,54,58.5}
    \draw (\x,0.5*\h-2) rectangle (\x+4.5,0.5*\h+2);
  \node[above] at (54,0.5*\h-2) {DTV};
  \draw[->] (38,0.5*\h) -- (45,0.5*\h);
  \draw[->] (47.25,0.5*\h+2) |- (38,1.5*\h);
  \draw[->] (51.75,0.5*\h+2) |- (38,2.5*\h);
  \draw[->] (56.25,0.5*\h+2) |- (38,3.5*\h);
  \draw[->] (60.75,0.5*\h+2) |- (38,4.5*\h+5);
\end{tikzpicture}\hspace*{4mm}
\caption{\label{fig:tls}A thread's TLS in glibc on x86-64. Addresses
increase upward. \code{libbaz.so} was loaded with \code{dlopen}.}
\end{figure}
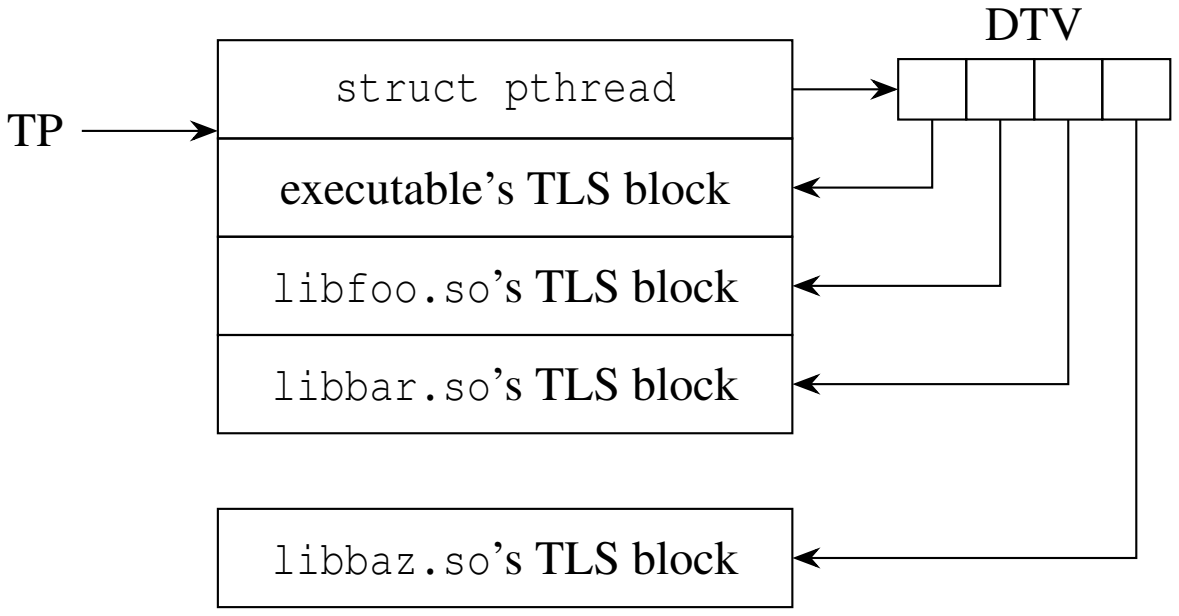

A thread-local variable (TLV) is a variable that has a separate value in
each thread. This is implemented by giving each thread a memory
area, called the \textit{TLS region}, for its copies of TLVs and metadata
about the thread. Figure~\ref{fig:tls} depicts the TLS region for glibc
on x86-64, which keeps the metadata in \code{struct pthread}.
Each ELF file contains the initial values of its TLVs in
a \code{PT_TLS} segment, which is copied into the region as the file's
\textit{TLS block}. A register called the \textit{thread pointer} (TP) holds an
address in the current thread's TLS region, so that the thread can
access the contents of the region relative to the TP.

The exact layout of the TLS region and the register used as the TP differ
among C libraries and processors, but the executable's TLS block is
always the closest to the TP, followed by those of the shared libraries.
With this layout, the most efficient way to access a TLV depends on
when its offset from the TP becomes known, which differs by the ELF file
that defines the TLV.
\begin{enumerate}
\item The offset of a TLV in the executable is known at link time,
because the executable's TLS block is next to the TP. The code
can therefore contain the TP-relative offset as a constant. On x86-64, the TLV can
be accessed with a single instruction.
\item The offset of a TLV in a shared library loaded at startup is not
known until load time, because where the library's TLS block is placed
depends on the sizes of the TLS blocks of the executable and the other libraries.
The loader writes the offset into a GOT entry, and code reads it from
there and adds it to the TP to materialize the address of the TLV.
This takes two instructions on x86-64.
\item A shared library loaded with \code{dlopen} generally cannot have
its TLS block in the TLS regions, because they have already been
allocated for the existing threads. Its TLS block is allocated
separately for each thread and is not at a fixed offset from the TP.
Each thread therefore has a table called the \textit{dynamic thread
vector} (DTV), which holds the address of each of its TLS blocks, and a
pointer to the table is stored at a fixed offset from the TP.
To access such a TLV, code calls the function \code{__tls_get_addr},
which finds the block through the DTV and returns the TLV's address.
\end{enumerate}
As these cases show, TLVs are made possible by the compiler, the linker
and the loader working together. The compiler has to choose one of these
ways when it compiles the code.
Since it cannot know in general whether a shared library will be loaded
with \code{dlopen}, code in a shared library calls
\code{__tls_get_addr} unless told otherwise. The linker may know more than the compiler about
where a TLV will be, and it rewrites the instructions
into a more efficient form when possible.

\subsection{Indirect functions}
\label{sec:ifunc}

Developers sometimes want to implement a library function in several
ways and choose the best one at run time. For example, the AVX-512 version of
\code{strlen} in glibc is fast but runs only on CPUs that support the
extended instruction set.
\textit{Indirect functions} (IFUNCs)
serve this purpose. An IFUNC is a symbol of a special type that points
not to the function itself but to a \textit{resolver} function, which returns the
address of the actual function to use. The linker makes every call to an
IFUNC go through the PLT. To apply a relocation that refers to an IFUNC,
the loader calls the resolver at the symbol's address and uses its
return value instead of the symbol's address,
so that every call through the PLT reaches the
implementation that the resolver chose.

\subsection{Initialization and finalization}
\label{sec:initfini}

In C++, the constructors of global variables run before \code{main}.
For each compilation unit that has such variables, the compiler emits a
function, called an \textit{initializer}, to invoke the constructors,
and places a pointer to the initializer in a section named \code{.init_array}. The linker merges the
\code{.init_array} sections into one and writes its location and size
to the dynamic table. After loading all the files, the loader runs the
initializers for each file in the reverse order of the file
dependencies.
That is, the initializers of a library that depends on no other library
run first, and those of the executable run last. An initializer can
therefore call library functions, since the libraries it depends on are
already initialized. For a file opened with
\code{dlopen}, the loader runs its initializers before \code{dlopen}
returns.

An ELF file can also have \textit{finalizers}, which run when the
process exits or the file is unloaded by \code{dlclose}. They are
collected in the same way from \code{.fini_array} sections and run in
the reverse order of the initializers.
A finalizer can therefore still call library
functions, since the libraries it depends on have not yet run their
finalizers.

\section{The Loader Interface}
\label{sec:design}

This section describes the interface that we defined between the loader
and libc. We had three requirements for it. First, it must not change
the ABI of existing programs: executables and shared libraries that
have already been built must run as before. Second, the loader and
libc must be upgradable independently: a new version of either must
work with an old version of the other. Third, it must not be specific
to one libc. In the resulting design, the loader owns
loading, linking and TLS, and libc owns the rest of the C runtime.

\subsection{Division of responsibilities}
\label{sec:alternatives}

Most of the loader's work is done by the time it lays out files in memory,
applies relocations and transfers control to the main program's entry point.
The simplest division would therefore be to let the loader build the
initial memory image and leave everything after that to libc.
This design, however, has two problems.

The first is \code{dlopen}. To provide it,
libc needs everything that the loader knows about the files
already loaded, such as their symbol tables, their dependencies and the
symbol search order. The loader's records thus become part of
the interface. This is the coupling that glibc has today
(\S\ref{sec:glibc}). \code{dlopen} also does at run time what the
loader does at startup: it finds a file from library search paths, maps it,
resolves symbols and applies
relocations. libc therefore needs a copy of most of the loader's code.
For our experimental loader and libc, a prototype of this design
shrank the loader by 15\,KiB but made libc 168\,KiB larger.
We therefore keep run-time loading in the loader. The same code loads a
library at startup and in \code{dlopen}, and the loader's records
remain private to it for the life of the process. libc's \code{dlopen}
and related functions forward their arguments to the loader.

The second is TLS. It does not clearly belong to either the loader or
libc, because it involves both the threads that libc creates and the
libraries that the loader loads.
There are thus two options: libc manages
TLS and the loader tells it about libraries, or the loader manages TLS
and libc tells it about threads. We chose the latter (\S\ref{sec:tp})
because the loader has to set up TLS for the initial thread in either case: it calls IFUNC
resolvers (\S\ref{sec:ifunc}) and initializers (\S\ref{sec:initfini})
at startup, and these functions may access TLVs before libc can run.
Setting up the initial thread requires the same code as setting up any
other thread, so managing TLS in libc would only duplicate that code.

\subsection{Interface overview}
\label{sec:iface}

Table~\ref{tab:iface} lists the functions that the loader provides
for libc in our design. These functions fall into four categories.

\begin{itemize}
\item \textbf{Dynamic loading.} libc's \code{dlopen} and related
  functions are thin wrappers around the corresponding functions of
  the loader. For example, \code{dlopen} calls \code{__ldso_dlmopen},
  and \code{dl_iterate_phdr} calls \code{__ldso_iterate_phdr}.
\item \textbf{Threads and TLS.} When libc creates a thread, it calls
  the loader to set up TLS for the new thread. When the thread
  terminates, libc calls the loader to release its TLS.
\item \textbf{Initialization and finalization.} At startup, libc
  calls the loader to obtain the address of the initial stack, from
  which it reads the parameters that the kernel passes to the
  process. At exit, it calls the loader to run finalizers.
\item \textbf{Fork.} libc calls the loader before and after the
  \code{fork} system call to ensure that the child inherits a
  consistent copy of the loader's state.
\end{itemize}

\begin{figure}[!t]
\centering
\begin{tikzpicture}[x=1mm,y=-1mm,font=\small,>={Stealth[scale=1.1]}]
  \def\L{5} \def\C{41.5} \def\P{77}
  \node[font=\small\bfseries] at (\L,-10) {loader};
  \node[font=\small\bfseries] at (\C,-10) {libc};
  \node[font=\small\bfseries] at (\P,-10) {program};
  \foreach \x in {\L,\C,\P}
    \draw[gray,line width=0.6pt] (\x,-7.5) -- (\x,56);
  \node[anchor=north east,gray,font=\small\itshape] at (77,-8) {Load time};
  \seqcall{\L}{\C}{-2}{IFUNC resolver}
  \seqcall{\C}{\L}{3}{\code{get_initial_stack}}
  \draw[->] (\L,8) -- node[above=0.5pt,pos=0.25,fill=white,
    inner xsep=1pt,inner ysep=0.5pt]{jump to \code{_start}} (\P,8);
  \draw[gray] (0,13) -- (84,13);
  \node[anchor=north east,gray,font=\small\itshape] at (77,13) {Run time};
  \seqcall{\P}{\C}{20.5}{\code{pthread_create}}
  \seqcall{\C}{\L}{22.1}{\code{tls_init}}
  \seqcall{\P}{\C}{28.5}{\code{dlopen}}
  \seqcall{\C}{\L}{30.1}{\code{dlmopen}}
  \seqcall{\P}{\C}{36.5}{\code{fork}}
  \seqcall{\C}{\L}{38.1}{\code{fork_prepare}}
  \seqcall{\C}{\L}{43.3}{\code{fork_child}}
  \seqcall{\P}{\C}{49.7}{\code{exit}}
  \seqcall{\C}{\L}{51.3}{\code{run_fini}}
\end{tikzpicture}
\caption{\label{fig:seq}Selected calls during startup, execution and
exit. Time flows downward. The \code{__ldso_} prefix is omitted from
loader function names.}
\end{figure}
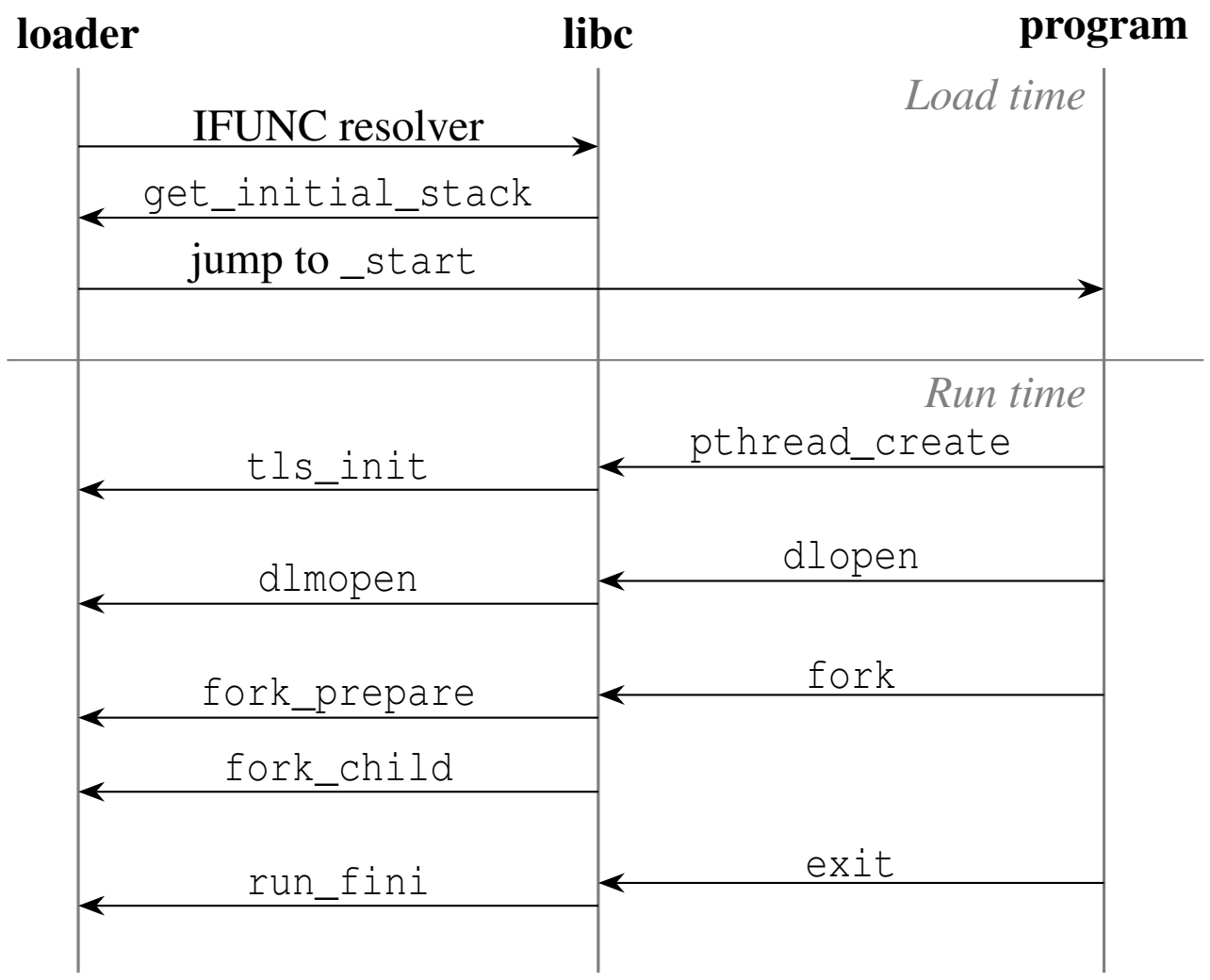

Figure~\ref{fig:seq} illustrates the interactions between the loader,
libc and the main program.

\begin{table}[t]
\centering
\small
\begin{tabular}{@{}L{0.85in}L{2.25in}@{}}
\toprule
Category & Names (\code{__ldso_} omitted) \\
\midrule
Dynamic loading & \code{dlmopen, dlclose, dlsym, dladdr, dlinfo, error_free, iterate_phdr} \\
\addlinespace[2pt]
Threads and TLS & \code{get_tls_size, tls_init, tls_fini, __tls_get_addr} \\
\addlinespace[2pt]
Initialization and finalization & \code{get_initial_stack, run_fini} \\
\addlinespace[2pt]
Fork & \code{fork_prepare, fork_parent, fork_child} \\
\bottomrule
\end{tabular}
\caption{\label{tab:iface}The functions common to all three C libraries.}
\end{table}

Of the 16 functions in Table~\ref{tab:iface}, 15 are intended to be
called only by libc.
We chose \code{__ldso_} as their common prefix. The remaining
function, \code{__tls_get_addr}, keeps its name because
existing executables and shared libraries call it directly to
access TLVs (\S\ref{sec:tlv}).
The loader, in turn, does not depend on libc, because it must work
even with programs that do not use libc. It has its own allocator
and locks and makes system calls directly.

Some C libraries have features that require additional support from
the loader. A loader therefore needs to provide a few additional
functions depending on which C libraries it supports.
Table~\ref{tab:ifaceext} lists these functions for glibc and FreeBSD's
libc. musl needs no additions. Both glibc and FreeBSD's libc need a
description of the loader's TLS layout for debuggers
(\S\ref{sec:debuggers}).
glibc also needs a profiling hook and a way for stack unwinders to
find the file containing a given address. FreeBSD's libc needs two
functions specific to FreeBSD, one to load a library from a file
descriptor and the other to defer signals (\S\ref{sec:freebsd}).

\begin{table}[t]
\centering
\small
\begin{tabular}{@{}L{0.85in}L{2.25in}@{}}
\toprule
Used by & Names (\code{__ldso_} omitted) \\
\midrule
glibc & \code{find_object}, \code{mcount, get_tls_debug} \\
musl & --- \\
FreeBSD's libc & \code{fdlopen, sigfastblock_word, get_tls_debug} \\
\midrule
Debuggers & \code{_r_debug, _dl_debug_state} on Linux;
  \code{r_debug, r_debug_state, _r_debug_postinit} on FreeBSD \\
\bottomrule
\end{tabular}
\caption{\label{tab:ifaceext}Additional functions for particular C
libraries, and the symbols used by debuggers (\S\ref{sec:debuggers}).}
\end{table}

An application may use the same loader for years while the
system upgrades libc.so. To keep old loaders working with new
versions of libc and vice versa, we never change the name, signature
or semantics of an existing function. Any new function must be
optional. libc can use a weak reference to such a function and call
it only if the loader provides it.

\subsection{Dynamic loading}
\label{sec:dynload}

Many of the dynamic loading functions in libc forward their arguments
to the corresponding functions of the loader. For example,
\code{dlinfo} calls \code{__ldso_dlinfo}, and \code{dladdr} calls
\code{__ldso_dladdr}. Some functions share a common implementation
in the loader. For example, glibc's \code{dlopen} and \code{dlmopen}
both call \code{__ldso_dlmopen}.

In some cases, however, the loader needs additional information.
To see why, consider how a shared library can use \code{dlsym} to
trace calls to \code{malloc}. Such a library defines a wrapper for
\code{malloc} that logs each call before passing it on to the original
\code{malloc}. By loading the library before libc with
\code{LD_PRELOAD}, we can make calls to \code{malloc} go to the
wrapper. The wrapper itself needs to obtain the address of the original
\code{malloc}. Since the wrapper comes first in the symbol search
order, \code{dlsym(RTLD_DEFAULT, "malloc")} would return the address
of the wrapper itself. The wrapper can instead call
\code{dlsym(RTLD_NEXT, "malloc")} to start the search just after
the library that called \code{dlsym}.

To implement \code{RTLD_NEXT}, the loader therefore needs to know
which file called \code{dlsym}. For this purpose,
\code{__ldso_dlsym} takes an extra argument, the return address of
\code{dlsym}.
The return address is the address of the instruction immediately
following the call to \code{dlsym}, so it lies in the file that
made the call. Since the loader knows where each file is mapped in
memory, it can identify the calling file and start the symbol
search just after it.

The loader also needs a way to report errors to libc.
When \code{dlopen} or a related function fails, the program can
call \code{dlerror} to obtain an error message. To implement
\code{dlerror}, libc saves the error information that it receives
from the loader. The loader returns this information in a dynamically
allocated structure. Since the loader and libc have separate memory
allocators, libc cannot release the structure with \code{free}.
Instead, it calls \code{__ldso_error_free} when the structure is no
longer needed.

\subsection{Thread-local storage}
\label{sec:tp}

In \S\ref{sec:alternatives}, we decided that the loader should
manage TLS. As described in \S\ref{sec:tlv}, however, a thread's TLS
region contains not only thread-local variables but also libc's
metadata about the thread. The loader and libc therefore have to
share the same memory region.

\begin{figure}[t]
\centering
\begin{tikzpicture}[x=1mm,y=1mm,font=\scriptsize,trim left=-0.5mm,trim right=82.5mm]
  \tikzset{ldr/.style={draw,fill=black!15},lib/.style={draw}}
  \begin{scope}[yshift=2mm]
    \node[anchor=west,font=\small] at (0,24.5) {x86-64};
    \draw[ldr] (22,22) -- (0,22) .. controls (1.6,20) and (-1.6,18) .. (0,16) -- (22,16) -- cycle;
    \node[align=center] at (11,19) {TLS blocks};
    \draw[ldr] (22,16) rectangle (31,22);  \node at (26.5,19) {Self};
    \draw[ldr] (31,16) rectangle (40,22);  \node at (35.5,19) {DTV};
    \draw[lib] (40,16) rectangle (55,22);  \node at (47.5,19) {libc};
    \foreach \y in {16,22} {
      \fill[white] (47,\y-0.2) rectangle (48,\y+0.2);
      \foreach \x in {47,48}
        \draw (\x,\y-0.75) .. controls (\x+0.9,\y-0.25) and (\x-0.9,\y+0.25) .. (\x,\y+0.75);
    }
    \draw[ldr] (55,16) rectangle (64,22);  \node at (59.5,18.7) {Canary};
    \draw (64,22) -- (82,22) .. controls (83.6,20) and (80.4,18) .. (82,16) -- (64,16) -- cycle;
    \node[align=center] at (73,19) {libc};
    \node at (22,14.3) {0};  \node at (31,14.3) {0x8};
    \node at (40,14.3) {0x10}; \node at (55,14.3) {0x28};
    \node at (64,14.3) {0x30};
    \draw[->] (22,25) node[above] {TP} -- (22,22);
  \end{scope}
  \node[anchor=west,font=\small] at (0,8.5) {ARM64};
  \draw (22,6) -- (0,6) .. controls (1.6,4) and (-1.6,2) .. (0,0) -- (22,0) -- cycle;
  \node at (11,3) {libc};
  \draw[ldr] (22,0) rectangle (31,6);  \node at (26.5,3) {DTV};
  \draw[lib] (31,0) rectangle (40,6);  \node at (35.5,3) {libc};
  \draw[ldr] (40,6) -- (82,6) .. controls (83.6,4) and (80.4,2) .. (82,0) -- (40,0) -- cycle;
  \node at (61,3) {TLS blocks};
  \node at (22,-1.7) {0};  \node at (31,-1.7) {0x8};
  \node at (40,-1.7) {0x10};
  \draw[->] (22,9) node[above] {TP} -- (22,6);
\end{tikzpicture}
\caption{\label{fig:tp}Memory around the thread pointer (TP). The
shaded parts belong to the loader, and libc chooses the layout of the
rest. Addresses increase to the right.}
\end{figure}
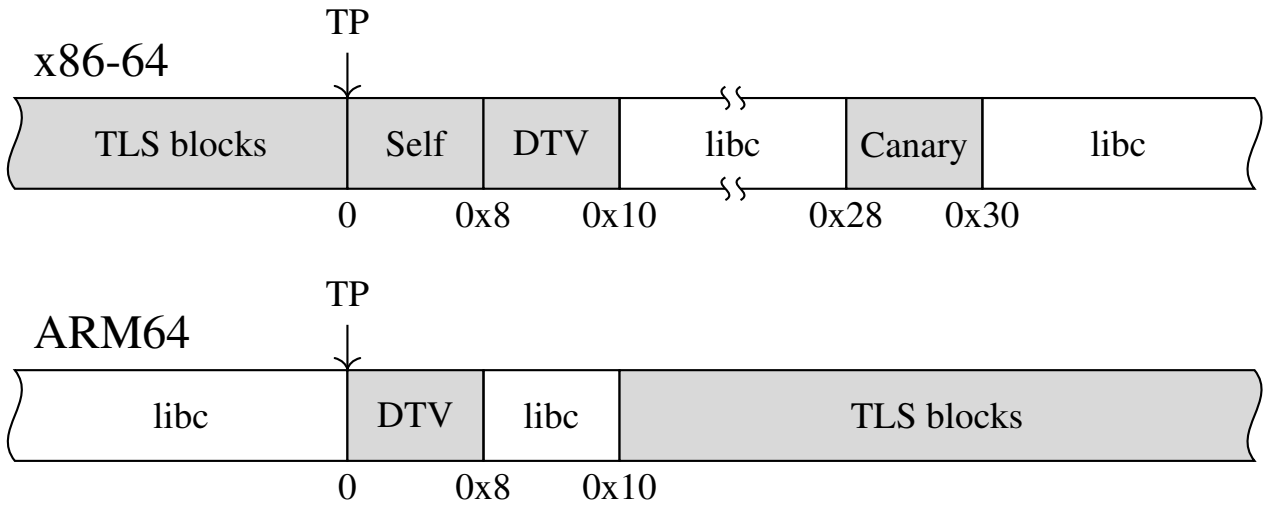

Figure~\ref{fig:tp} shows how the loader and libc share the TLS
region on x86-64 and ARM64. The loader is responsible for the
following parts.

\begin{itemize}
\item \textbf{TLS blocks.} The loader lays out the TLS blocks and
  copies the initial values of the TLVs into them.
  libc does not know which ELF files are loaded or how large their
  TLS segments are.
\item \textbf{Self pointer.} On x86-64, the TP is held in a special
  register called FS. A program can always access memory relative to
  FS, but it cannot always read FS itself directly. The loader
  therefore stores the value of FS at the address that FS points to,
  so that a program can obtain the TP by reading FS:0. ARM64 needs
  no self pointer because its TP register can be read directly.
\item \textbf{DTV pointer.} The loader allocates and maintains the DTV
  for each thread. It stores a pointer to the DTV at offset 8 from
  the TP on x86-64 and at offset 0 on ARM64. libc never accesses
  the DTV.
\item \textbf{Stack canary.} On x86-64, code compiled with stack
  protection reads the stack canary from FS:0x28. The loader
  initializes the canary to a random value before calling any IFUNC
  resolver or initializer, since these functions may be compiled
  with stack protection. On ARM64, the stack canary is a global
  variable in libc (\S\ref{sec:secrets}) and occupies no space in
  the TLS region.
\end{itemize}

The loader and libc also have to agree on who allocates the TLS
region. For the initial thread, the loader has to allocate it because
TLS must be available before libc can run. The loader, however, does
not know how much space libc needs for its thread metadata. In our
design, the loader reserves a fixed amount of space for libc, 4\,KiB
above the TP on x86-64 and below the TP on ARM64. This is enough for
both glibc and musl. glibc's thread metadata, the larger of the two,
takes about 2.3\,KiB on x86-64.

For threads created at run time, libc allocates the TLS region.
It calls \code{__ldso_get_tls_size} to obtain the size of the loader's
part of the region and the required alignment of the TP. With this
information, libc can allocate the entire TLS region, including space
for its own thread metadata. It then calls \code{__ldso_tls_init} to
initialize the loader's part of the region.

When a thread terminates, libc calls \code{__ldso_tls_fini} to let
the loader release the thread's DTV and any dynamically allocated
TLS blocks. libc can then release the TLS region itself.

\subsection{Initialization and finalization}
\label{sec:init}

The \textit{initial stack} that the kernel prepares for a new process
contains the command-line arguments, environment variables and an
array called the \textit{auxiliary vector}. Some of libc's initializers
and IFUNC resolvers read this array at startup. For example, an
initializer may need the page size, while an IFUNC resolver may need
to know which instruction set extensions the CPU supports.
When the kernel transfers control to the loader, it passes the address
of the initial stack. The loader saves this address so that libc can
retrieve it by calling \code{__ldso_get_initial_stack}.

When a program terminates normally, libc's \code{exit} function calls
\code{__ldso_run_fini} to run the finalizers of the loaded libraries.

\subsection{Fork}
\label{sec:fork}

When a thread in a multi-threaded process calls \code{fork}, only
that thread exists in the child process. If another thread is in the
middle of updating the loader's internal data structures, the child
inherits these structures in an inconsistent state.

To prevent this, libc calls \code{__ldso_fork_prepare} before the
\code{fork} system call. This function acquires the loader's locks
so that no other thread can modify the loader's internal data
structures during the system call. After the system call, libc calls
\code{__ldso_fork_parent} in the parent and \code{__ldso_fork_child}
in the child to release the locks. In the child, the loader also
discards its records of the other threads' TLS regions.

\subsection{Secrets}
\label{sec:secrets}

For security reasons, some variables in libc must be set to random values
before any of its code runs.
One example is the \textit{pointer guard}, a random value used to scramble some pointers
in writable memory, such as the return address that \code{setjmp} saves
for \code{longjmp}. This prevents an attacker who overwrites a saved
address from choosing where the program jumps. Another is the stack
canary on ARM64, which is a global variable in libc rather than a
word in the TLS region. Both values must be unpredictable and should be
read-only once set. In the original glibc, ld.so initializes them for
libc. We want the loader to do the same, but without hard-coding
knowledge of libc into the loader.

\code{PT_OPENBSD_RANDOMIZE} is an ELF segment type for
data that is filled with random bytes at load time. Although only OpenBSD
currently supports it, the mechanism is not specific to the operating system,
so we adopt it in our design.
We put libc variables that need to be randomized in
a section named \code{.openbsd.randomdata}, which the linker covers
with a segment of this type.

The Linux kernel passes a 16-byte random value to each new process
via the initial stack. The loader uses the ChaCha20 stream
cipher~\cite{bernstein08chacha} to expand this value into enough
random bytes to fill the \code{PT_OPENBSD_RANDOMIZE} segment. It also
overwrites the original random value on the initial stack so that the
contents of the segment cannot be recomputed.

To make these variables read-only after initialization, we modified
the mold linker~\cite{mold} to place the \code{PT_OPENBSD_RANDOMIZE}
segment in RELRO, the region that the loader makes read-only after
applying relocations.

\subsection{Debuggers}
\label{sec:debuggers}

To support existing debuggers, we preserve the interfaces through which
they find loaded files and TLVs. On Linux, a debugger reads the list of
loaded files from \code{_r_debug}, a variable in the loader. The loader
calls an empty function, \code{_dl_debug_state}, whenever the list
changes, so the debugger can follow changes by setting a breakpoint
there.

To display a TLV, a debugger has to find its address in a given
thread. Debuggers usually rely on libthread\_db, a library provided
by libc, to compute this address. To do so, libthread\_db needs to
know the layout of the DTV. In our design, however, the layout may
differ from one loader to another. The loader therefore provides
\code{__ldso_get_tls_debug}, which returns a description of the
layout, including the size of each DTV entry and the offset of the
TLS block pointer within it. libc makes this information available
to libthread\_db. The same libthread\_db can thus work with loaders
that use different layouts.

\section{Separating Existing C Libraries}
\label{sec:libcs}

We modified three existing C libraries, glibc, musl and FreeBSD's libc,
to use the interface described in \S\ref{sec:design}. We chose these
libraries because they differ in how the loader and libc are organized.
In glibc, the two share private data structures. In musl, they are part
of the same file. FreeBSD's libc lets us test the interface on a
kernel other than Linux. In each case, we separated the loader from the
rest of the C library so that the two communicate only through our
interface. We preserved the ABI for existing programs.

We tested each of the three C libraries with two different loaders.
First, we ran each library's test suite with its own loader to check
that the separation preserved the library's behavior. We then replaced
the loader with lode (\S\ref{sec:loader}), a loader that we wrote from
scratch, and ran the tests again to verify that libc works with an
independently developed loader.

We used Claude Code (Fable 5.2) to write most of the code for this
paper, including lode and the changes to the three C libraries. The
sizes of the changes we report below exclude tests, build files,
comments and blank lines.

\subsection{GNU libc}
\label{sec:glibc}

In glibc, the loader and libc have access to each other's internal
data structures. Most of the work in separating the two consisted of
eliminating these dependencies. For example, \code{dlsym},
\code{dladdr} and \code{dlinfo} are implemented in libc.so and
traverse ld.so's list of loaded files. We moved their implementations
into ld.so, leaving only thin wrappers in libc.so that call the
corresponding functions of our interface.

There are also dependencies in the other direction. For example, when
\code{dlopen} loads a library that requires static TLS, ld.so traverses
libc's lists of threads to initialize the library's TLS block for every
existing thread. We gave ld.so its own list of threads, which it updates
whenever libc calls \code{__ldso_tls_init} or \code{__ldso_tls_fini}
(\S\ref{sec:tp}). We also gave ld.so its own memory allocator and locks
so that it no longer has to call libc for these services.

Both ld.so and libc need to know which features the CPU supports.
In the original glibc, ld.so detects these features at startup and
stores the result in an internal data structure called
\code{_rtld_global_ro}. libc's IFUNC resolvers (\S\ref{sec:ifunc})
read this structure to choose among different implementations of
functions such as \code{memcpy}. We changed libc to detect the CPU
features itself when its first IFUNC resolver runs. This duplicates
a small amount of work at startup but allows ld.so and libc to
evolve independently.

glibc's ld.so exports a few public symbols specific to glibc, such as
\code{__libc_stack_end} and \code{__rseq_offset}. Existing binaries may
refer to these symbols, so we cannot simply remove them. We moved them
to libc.so so that other loaders do not have to provide them.

Our changes to glibc~2.44 added about 2,800 lines of code and removed
about 1,800. After stripping debug information, ld.so is 3.2\% larger
than before and libc.so is 2.8\% larger.

We built both the original and the reorganized glibc with mold, which
produces the segment for random data (\S\ref{sec:secrets}). We then
ran glibc's test suite on both versions. The two versions gave
identical results for all 7,607 tests they have in common on x86-64
and all 7,234 on ARM64.

Much of the reorganization simply moves existing code between ld.so
and libc.so. At startup, however, the two now perform some of the same
work independently. This incurs a one-time overhead of about
36\,$\mu$s per process, as measured with a ``Hello world'' program on
x86-64. Roughly half of this overhead comes from reading
\code{/etc/ld.so.cache} twice, as both ld.so and libc now read this
file to obtain glibc's system-wide configuration settings. We attribute
much of the remaining overhead to other work that libc repeats, such
as detecting CPU features and locating functions in the vDSO.

\subsection{musl libc}
\label{sec:musl}

In musl, the loader and libc are the same file~\cite{musl-design}.
The loader can therefore use libc's thread metadata, allocator and
locks directly. It can also use libc's utility functions, such as
\code{strlen} and \code{snprintf}. We split this file into two, ld.so
and libc.so. We gave ld.so its own copies of the utility functions,
as well as its own allocator, locks and list of threads.
The split increased the total size of the binaries by 4.8\%,
from 646\,KiB to 677\,KiB.

Our interface does not force musl to behave like glibc. For example,
musl never unloads a library; its \code{dlclose} does nothing except
check that the given handle is valid. The reorganized musl keeps this
behavior. Its \code{dlclose} validates the handle with
\code{__ldso_dlinfo} and never calls \code{__ldso_dlclose}.

Our changes to musl~1.2.6 added about 1,500 lines of code and removed
about 600. We ran libc-test, a test suite for musl, on both the original
and the reorganized musl. The two versions gave identical results for
all tests.

\subsection{FreeBSD libc}
\label{sec:freebsd}

FreeBSD's loader is already more independent of libc than
glibc's loader is. It makes system calls directly and has its own
memory allocator. However, it relies on FreeBSD's thread library,
libthr, to acquire and release locks. We gave the loader its own locks,
implemented using the kernel's \code{_umtx_op} system call.

Supporting FreeBSD required two additions to our interface. FreeBSD
provides a variant of \code{dlopen} called \code{fdlopen}, which takes
a file descriptor instead of a file name. We added \code{__ldso_fdlopen}
to support this function.

The second addition concerns signal delivery. Both the loader and
libthr need to defer signals while holding certain locks. FreeBSD
provides a mechanism called \code{sigfastblock} that allows a thread
to defer signals without making a system call. The thread registers
a word of memory with the kernel and can then defer signals simply by
writing to that word. The kernel allows only one such word per thread,
so the loader and libthr have to share it. We added
\code{__ldso_sigfastblock_word} to let libthr obtain the address of
the word registered by the loader.

We chose to drop one feature of FreeBSD's loader. When \code{dlopen}
loads a library that requires an executable stack, the original loader
calls libthr to make the stacks of all existing threads executable.
Preserving this behavior would require another extension to our
interface. We decided against it because we consider this behavior
obsolete and a security risk. The reorganized loader simply
refuses to load such a library.

Our changes to FreeBSD~15.1 added about 2,000 lines of code and
removed about 1,300. We ran FreeBSD's test suite of 8,810 test cases.
Our changes affected the result of only one test, which checks whether
\code{dlopen} can make the stack executable.

\subsection{The lode loader}
\label{sec:loader}

The experiments in the preceding subsections showed that our interface
is sufficient to implement the existing loaders with little change in
their behavior. To see whether an independently developed loader could
take their place, we wrote a new loader, lode, from scratch.

lode is written in Rust and supports glibc, musl and FreeBSD's libc.
It implements the common interface and all the libc-specific additions in
Table~\ref{tab:ifaceext}.
The choice of libc is made at compile time.
lode consists of about 8,600 lines of Rust and 850 lines of assembly,
and supports both x86-64 and ARM64.

Our goal was to implement enough functionality in lode to run
real-world applications. Since we can replace the loader for individual
applications without affecting the rest of the system, we did not have
to implement every feature that other applications on the system might
depend on.

We replaced each libc's own loader with lode and reran the tests
described in the preceding subsections. Of the 5,326 glibc tests we
ran with dynamically linked programs, 71 gave different results with
lode. Forty of these tests exercise features that lode does not
implement, such as \code{LD_AUDIT} and the separate namespaces
supported by \code{dlmopen}. The remaining 31 tests make assumptions
specific to glibc's loader. For example, some look for particular
strings in its debugging output, while others directly access private
fields of its data structures.
For musl, all 339 dynamically linked tests gave identical results with
either loader. For FreeBSD, 15 of the 2,360 tests failed only with lode
because of differences in loader functionality.

In our experiments, we ran lode as a command, passing it the path of
the program to run. This allows users to replace the loader without
modifying an existing executable. Application developers can also
choose lode at build time, either by specifying its path in the
executable's \code{PT_INTERP} segment or by linking lode statically
into the executable. In all three cases, the application can use the
same libc.so, which the system can upgrade independently.

\section{Customizing Program Loading}
\label{sec:custom}

With our interface, developers can customize how their applications
are loaded without affecting other applications on the same system.
To illustrate what this makes possible, we added three features to
lode. The first allows a dynamically linked program and its shared
libraries to be distributed as a single executable file. The second
improves security by reducing the number of possible targets of
indirect branches. The third reduces startup time and memory usage by
applying relative relocations to each page only when it is first
accessed.

None of these features required changes to libc or to our interface.
Table~\ref{tab:custom} shows how many lines of code we added to the
loader and to other components to implement each feature.

\begin{table}[t]
\centering
\small
\begin{tabular}{@{}lrl@{}}
\toprule
& \multicolumn{2}{l}{Lines added} \\
\cmidrule(l){2-3}
Feature & Loader & Elsewhere \\
\midrule
Single-file dynamic linking & 149 & 53 (merge tool) \\
Load-time landing pad elision & 259 & 415 (mold) \\
Page-in linking & 442 & 389 (eBPF) \\
\bottomrule
\end{tabular}
\caption{\label{tab:custom}Lines of code added for the three loader
features, counted without comments and blank lines.}
\end{table}

The performance measurements in this section were taken on a 64-core
AMD Ryzen Threadripper 7980X running Ubuntu~24.04. Run times are
medians of at least 30 runs. The page-in linking experiment
(\S\ref{sec:pagein}) used a virtual machine with the bpf\_fault kernel.

\subsection{Single-file dynamic linking}
\label{sec:bundle}

It is often convenient to distribute a dynamically linked program as a
single file that contains all the shared libraries it depends on. The
difficulty is that the loader expects each shared library to be a
separate file.

Existing packaging tools work around this limitation in different ways.
PyInstaller extracts the bundled libraries to a
temporary directory and starts a new process with that directory in
\code{LD_LIBRARY_PATH}~\cite{pyinstaller-onefile,pyinstaller-bootloader}.
AppImage bundles an executable and its libraries into a SquashFS image,
mounts it through FUSE at run time and launches the application from
it~\cite{appimage-arch}.
These workarounds are unnecessary if the loader can simply load multiple
shared libraries from a single file. Android's loader, for example,
can load shared libraries directly from application
packages~\cite{android-linker-changes}.

We extended lode to load shared libraries from the executable itself.
Our bundling tool appends the shared libraries to the executable,
together with an index of library names and their offsets within the
file. When looking for a library, lode consults the index before
searching any directory. If it finds the library in the index, it maps
the library's segments from the corresponding offset in the executable.

We tested this feature with LibreOffice~26.8. We bundled the executable
and its 177 shared libraries into a single file. The resulting
executable runs without loading any shared libraries from external files.

\subsection{Load-time landing pad elision}
\label{sec:ibt}

Indirect branch tracking (IBT) is a security feature of Intel processors
that restricts the targets of indirect branches. With IBT enabled
on x86-64, every indirect call or jump must land on an \code{endbr64}
instruction~\cite{intel-cet}, commonly called a \textit{landing pad}.
This prevents an attacker who overwrites a function pointer from
transferring control to an arbitrary address. The fewer landing pads
a program has, the fewer choices an attacker has.

A call through a function pointer is an indirect call. With IBT
enabled, any function that can be called this way must begin with
a landing pad. A function that is
only called directly does not need one. When building a shared library,
however, the static linker cannot tell whether an application will
take the address of an exported function, so it has to retain
a landing pad for every exported function.
The loader is in a better position to make this decision. At startup,
it knows which executable and shared libraries make up the program.
It can therefore examine all of them to determine which functions
actually have their addresses taken.

The idea of removing unnecessary landing pads at load time has been
explored in two previous studies, NOPout~\cite{gaidis23fineibt} and
NOPoutNG~\cite{gaidis25nopoutng}. Both implement this feature in a
library loaded with \code{LD_PRELOAD} so that they can work with an
unmodified loader.
This approach, however, requires the library to repeat some of the
loader's work. For example, NOPoutNG performs its own symbol resolution
to determine which functions the loaded files refer to.

The loader already modifies the program's memory image at load time
to apply relocations. Removing unnecessary landing pads is a natural
extension of this work.
To determine whether a function needs a landing pad, lode needs to
know whether any of the loaded files take its address. References
within an ELF file, however, are often resolved by the static linker
and are therefore invisible to the loader. We modified mold to
preserve this information in each ELF file. Together with the
relocations that lode processes at load time, this information allows
lode to determine which functions have their addresses taken anywhere
in the program. This analysis assumes that lode can identify all such
functions at startup. Programs that use \code{dlopen} or \code{dlsym}
may therefore not work with this feature enabled.

We tested this feature with Clang~23 linked against \code{libLLVM.so}
and \code{libclang-cpp.so}. The static linker alone could eliminate
13\% of the landing pads. With the help of the loader, we could
eliminate 59\%. The additional processing at load time increased
startup time by about 6\,ms.
Since our processor lacks IBT support, we used Intel
SDE~\cite{intel-sde} to emulate IBT for Clang and the two libraries.
The emulator reported no violations while Clang compiled a few
C and C++ source files.

\subsection{Page-in linking with bpf\_fault}
\label{sec:pagein}

By default, the loader applies all data relocations at startup. This causes a large
number of minor page faults and triggers copy-on-write in the kernel.
A program rarely accesses all the pages of its image, so part of
this initial work ends up being wasted.
\textit{Page-in linking} is a technique for deferring the cost of
relocation until a page is first accessed. When a page fault occurs,
the kernel applies the relocations for that page. bpf\_fault implements
page-in linking with a page fault handler written in eBPF and a patch
to glibc's
ld.so~\cite[\S 5.2]{zussman26bpffault}.

We implemented page-in linking in lode using the same kernel as
bpf\_fault and an eBPF program of our own. At startup, lode registers
the table of relative relocations with the kernel so that the eBPF
program can apply them as pages are accessed.
The loader still applies all other types of relocations at startup.

We tested page-in linking by running \texttt{chrome -{}-version} with
Chromium~157. The Chromium executable contains 1.2 million relative
relocations spread over 3,458 pages. Without page-in linking, the
loader writes to all of these pages at startup. With page-in linking,
it needs to relocate only about 22 of them. The run time of the command
fell from 16.3\,ms to 9.6\,ms, and the private dirty memory of the
process from 15.6\,MiB to 2.1\,MiB.

\section{Discussion}
\label{sec:discussion}

\paragraph{Path to adoption.} Application developers need not wait
for glibc to adopt our interface. The modified version of glibc that
we developed in \S\ref{sec:glibc} can be shared by all applications
that use custom loaders. A single group of developers can maintain
this fork, and Linux distributions can package it alongside the
standard glibc. An application that uses a custom loader would then
simply depend on this package.

\begin{table}[t]
\centering
\small
\renewcommand{\arraystretch}{1.07}
\setlength{\tabcolsep}{5pt}
\begin{tabular}{@{}rL{1.27in}L{1.53in}@{}}
\toprule
Year & Feature & Part of the interface \\
\midrule
1999 & Symbol versioning & argument of \code{__ldso_dlsym} \\
1999 & Profiling (\code{LD_PROFILE}) & \code{__ldso_mcount} \\
1999 & \code{$ORIGIN} in search paths & \\
2001 & \code{dl_iterate_phdr} & \code{__ldso_iterate_phdr} \\
2002 & Thread-local storage & TLS functions, TP layout \\
2002 & Prelinking & \\
2003 & \code{dl{addr1,dlinfo}} & \code{__ldso_dl{addr,info}} \\
2003 & PIE & \\
2004 & RELRO & \\
2004 & \code{dlmopen} & \code{__ldso_dlmopen} \\
2006 & Stack guard & random data, canary word \\
2006 & Pointer guard & random data \\
2006 & Auditing (\code{LD_AUDIT}) & \\
2006 & GNU hash table & \\
2008 & TLS descriptors & \\
2009 & IFUNC & \code{__ldso_get_initial_stack} \\
2017 & Tunables & \\
2018 & Shadow stacks (x86-64) & \\
2020 & BTI (ARM64) & \\
2021 & glibc-hwcaps directories & \\
2022 & Restartable sequences & \\
2022 & \code{_dl_find_object} & \code{__ldso_find_object} \\
2022 & RELR & \\
2024 & PLT rewriting & \\
2025 & Shadow stacks (ARM64) & \\
\bottomrule
\end{tabular}
\caption{\label{tab:history}Timeline of glibc's dynamic linking
features and the parts of our interface that support them. A blank entry
indicates that the feature requires no changes to the interface.
}
\end{table}

\paragraph{Stability of the interface.} To assess the stability of
our interface, we examined the dynamic linking features that glibc
has gained over the past three decades~\cite{glibc-news}.
Table~\ref{tab:history} lists these features
and the parts of our interface that support them.

Most of these features need no special support from the interface.
For example, the loader can use a new on-disk hash table format to
look up symbols without any change to libc. In other cases, the loader and
libc can each obtain the information they need independently
(\S\ref{sec:glibc}).

For the period after 2006, Table~\ref{tab:history} lists only two
features with corresponding functions in our interface. Some of
glibc's IFUNC resolvers need access to the initial stack, so our
interface includes \code{__ldso_get_initial_stack} (\S\ref{sec:init}).
The other function, \code{__ldso_find_object}, is just an optimization.
Without it, stack unwinders can still find the file containing a given
address using \code{dl_iterate_phdr}, but \code{__ldso_find_object}
is faster. We designed the
interface with the benefit of hindsight, but this history suggests
that additions will be infrequent.

\paragraph{Maintaining a custom loader.} Even if the interface
between the loader and libc remains stable, the ELF format itself
continues to evolve. Applications that statically link a loader may
therefore need to be rebuilt from time to time. For example, if a
Linux distribution starts building its shared libraries with RELR
(\S\ref{sec:cost}), applications that embed a loader without RELR
support must be rebuilt with a loader that supports it.
Such changes to the ELF format are relatively infrequent, however.
Most changes to libc, such as the addition of new system call wrappers
or support for a new version of Unicode, require no changes to the
loader.

Another consideration is how often a custom loader would need
security updates. A bug in the loader's handling of a malformed ELF
file is unlikely to pose a security risk. This is because
anyone who can supply an
arbitrary ELF file to the loader can already execute arbitrary code
in the process, since executing the code in the file is precisely
what the loader is supposed to do.

The security record of glibc is consistent with this observation.
Of the 98 CVEs listed in
glibc's release notes and security advisories since the release of
version~2.23 in 2016~\cite{glibc-news,glibc-advisories}, only 11
concerned loading.
Nine of these involved programs running in secure-execution mode,
such as set-user-ID programs. The remaining two are issues
that the glibc project does not consider vulnerabilities. This record suggests that
developers who use a custom loader only for unprivileged programs
would rarely need to release an urgent security fix for it.

\paragraph{Scope and limitations.} Some tools rely on implementation
details of glibc that our interface does not preserve. For example,
when a program loads a library with \code{dlopen}, glibc's loader
uses \code{malloc} to allocate the library's TLS blocks.
ThreadSanitizer~\cite{llvm-tsan} and LeakSanitizer~\cite{llvm-lsan}
rely on these calls to \code{malloc} to locate the blocks. Our loaders use their own
allocators (\S\ref{sec:tp}), so these tools miss the blocks.
We do not consider this a limitation specific to our design.
Dependencies on glibc internals are inherently fragile, and tools
with such dependencies may need to be updated even when glibc
itself changes.

In our design, the loader makes system calls directly without going
through libc, so we assume that the kernel's system call interface
is stable. Linux guarantees this, and FreeBSD maintains backward
compatibility through compatibility layers.

\section{Related Work}
\label{sec:related}

\paragraph{Loader interfaces in other systems.} Several systems keep
the loader and libc in separate files, as glibc does. OpenBSD comes
closest to our division of responsibilities, but its loader and libc
are still coupled in a few ways. Its libc obtains a table of ten functions from
the loader~\cite{openbsd-bootcleanup}, including functions for TLS
allocation and run-time loading. The table is private to a release.
The loader also initializes fields of libc's thread
structure~\cite{openbsd-tib} and obtains its locks from libpthread.so.
Since OpenBSD supports only static TLS, \code{dlopen}
cannot load a library that defines TLVs. Our interface supports dynamic
TLS and lets the two components be upgraded independently.

In Android, the loader and libc share private state, including
information about TLS allocation, and are shipped together as one
module~\cite{bionic-globals}. Apple's dyld and libSystem call each
other through private tables of functions, and dyld uses libSystem's
allocator~\cite{dyld-libsystemhelpers}.

\paragraph{Loader research.} Castes and Ghosn developed Spidl, a
loader that can be customized by adding modules~\cite{castes23narrowwaist}.
Spidl divides the loading process into phases, such as collecting
dependencies, mapping files into memory and applying relocations.
Developers can write modules to customize individual phases. Our
approach allows developers to replace the entire loader without
imposing any particular internal structure on it.

Several projects have explored ways to improve program loading.
iFed~\cite{ren22ifed} transforms shared libraries at load time,
MatR~\cite{zakaria25matr} reuses symbol resolution results across
executions, and bpf\_fault~\cite{zussman26bpffault} defers relocations
until page faults occur. Our work is complementary to these projects.
With our interface, such customizations can be implemented and
deployed without changing libc.

\section{Conclusion}

We showed that the loader and libc can be developed and upgraded independently.
The key is a small interface in which the loader owns loading, linking
and TLS and libc owns the rest of the C runtime. We reorganized glibc,
musl and FreeBSD's libc around this interface without changing their ABIs. lode, a
loader that we wrote from scratch, works with all three. We added three
features to it, and each required only a small change to the loader and
none to libc. With this separation, application developers can
implement and deploy new loader features on their own, without
affecting other applications.

\bibliographystyle{plain}
\bibliography{references}

@misc{maskray21relr,
  author = {Fangrui Song},
  title = {Relative relocations and {RELR}},
  year = {2021},
  month = oct,
  note = {\url{https://maskray.me/blog/2021-10-31-relative-relocations-and-relr}}
}

@misc{chaudhry17relr,
  author = {Rahul Chaudhry},
  title = {Proposal for a new section type {SHT\_RELR}},
  howpublished = {generic-abi mailing list},
  year = {2017},
  note = {\url{https://groups.google.com/g/generic-abi/c/bX460iggiKg}}
}

@inproceedings{zussman26bpffault,
  author = {Tal Zussman and Riju Dey and Hasan Zengin and Yiming Fang and David Hildenbrand and Asaf Cidon},
  title = {It's the Kernel's Fault! {Custom} Page Fault Handling With bpf\_fault},
  booktitle = {ACM Symposium on Operating Systems Principles (SOSP)},
  year = {2026},
  note = {\url{https://doi.org/10.1145/3830418.3843896}}
}

@misc{musl-design,
  title = {{musl libc: Design Concepts}},
  note = {\url{https://wiki.musl-libc.org/design-concepts}}
}

@misc{musl,
  title = {musl libc},
  note = {\url{https://musl.libc.org/}}
}

@misc{glibc,
  title = {The {GNU} {C} Library},
  note = {\url{https://www.gnu.org/software/libc/}}
}

@inproceedings{mold,
  author = {Rui Ueyama},
  title = {mold: A Massively Parallel Linker},
  booktitle = {ACM International Conference on Architectural Support for Programming Languages and Operating Systems (ASPLOS)},
  year = {2027},
  note = {\url{https://doi.org/10.1145/3845814.3850064}}
}

@inproceedings{bernstein08chacha,
  author = {Daniel J. Bernstein},
  title = {{ChaCha}, a Variant of {Salsa20}},
  booktitle = {Workshop Record of the State of the Art of Stream Ciphers ({SASC})},
  year = {2008},
  note = {\url{https://cr.yp.to/chacha/chacha-20080128.pdf}}
}

@misc{llvm-tsan,
  author = {{LLVM Project}},
  title = {{ThreadSanitizer}},
  note = {\url{https://clang.llvm.org/docs/ThreadSanitizer.html}}
}

@misc{llvm-lsan,
  author = {{LLVM Project}},
  title = {{LeakSanitizer}},
  note = {\url{https://clang.llvm.org/docs/LeakSanitizer.html}}
}

@misc{lld-7-release-notes,
  author = {{LLVM Project}},
  title = {{LLD 7.0.0 Release Notes}},
  year = {2018},
  note = {\url{https://releases.llvm.org/7.0.0/tools/lld/docs/ReleaseNotes.html}}
}

@misc{lld,
  author = {Rui Ueyama},
  title = {{lld}: A Fast, Simple and Portable Linker},
  howpublished = {LLVM Developers' Meeting},
  year = {2017},
  note = {\url{https://llvm.org/devmtg/2017-10/slides/Ueyama-lld.pdf}}
}

@misc{intel-cet,
  author = {{Intel Corporation}},
  title = {{Control-flow Enforcement Technology Specification}},
  howpublished = {Revision 3.0},
  year = {2019},
  month = may
}

@misc{intel-sde,
  author = {{Intel Corporation}},
  title = {{Intel} Software Development Emulator},
  note = {\url{https://www.intel.com/content/www/us/en/developer/articles/tool/software-development-emulator.html}}
}

@misc{gabi,
  author = {{The Santa Cruz Operation and AT\&T}},
  title = {System {V} Application Binary Interface, Edition 4.1},
  year = {1997},
  note = {\url{https://www.sco.com/developers/devspecs/gabi41.pdf}}
}

@misc{glibc-news,
  author = {{The GNU C Library}},
  title = {{NEWS}},
  note = {\url{https://sourceware.org/git/?p=glibc.git;a=blob;f=NEWS}}
}

@misc{glibc-advisories,
  author = {{The GNU C Library}},
  title = {Security advisories},
  note = {\url{https://sourceware.org/git/?p=glibc.git;a=tree;f=advisories}}
}

@inproceedings{castes23narrowwaist,
  author = {Charly Castes and Adrien Ghosn},
  title = {Dynamic Linkers Are the Narrow Waist of Operating Systems},
  booktitle = {Workshop on Programming Languages and Operating Systems (PLOS)},
  year = {2023},
  note = {\url{https://doi.org/10.1145/3623759.3624548}}
}

@inproceedings{ren22ifed,
  author = {Yuxin Ren and Kang Zhou and Jianhai Luan and Yunfeng Ye and Shiyuan Hu and Xu Wu and Wenqin Zheng and Wenfeng Zhang and Xinwei Hu},
  title = {From Dynamic Loading to Extensible Transformation: An Infrastructure for Dynamic Library Transformation},
  booktitle = {USENIX Symposium on Operating Systems Design and Implementation (OSDI)},
  year = {2022},
  note = {\url{https://www.usenix.org/conference/osdi22/presentation/ren}}
}

@misc{zakaria25matr,
  author = {Farid Zakaria and Andrew Quinn and Thomas R. W. Scogland},
  title = {Symbol Resolution {MatRs}: Make it Fast and Observable with Stable Linking},
  howpublished = {arXiv},
  year = {2025},
  note = {\url{https://arxiv.org/abs/2501.06716}}
}

@misc{meeks05bdirect,
  author = {Michael Meeks},
  title = {-{Bdirect} linking patch},
  howpublished = {binutils mailing list},
  year = {2005},
  month = oct,
  note = {\url{https://sourceware.org/ml/binutils/2005-10/msg00436.html}}
}

@misc{openbsd-bootcleanup,
  author = {Philip Guenther},
  title = {ld.so boot cleanup support},
  howpublished = {OpenBSD commit c0197e40dd},
  year = {2019},
  month = may,
  note = {\url{https://github.com/openbsd/src/commit/c0197e40dd4094880fe205f9c12d3e12e14e7ff3}}
}

@misc{openbsd-tib,
  author = {Philip Guenther},
  title = {Use a Thread Information Block in both single and multi-threaded programs},
  howpublished = {OpenBSD commit fe38b55cb0},
  year = {2016},
  month = may,
  note = {\url{https://github.com/openbsd/src/commit/fe38b55cb0aae270de3f844146814682e8cd345c}}
}

@misc{bionic-globals,
  author = {{Android Open Source Project}},
  title = {bionic: libc/private/bionic\_globals.h},
  note = {\url{https://android.googlesource.com/platform/bionic/+/refs/heads/main/libc/private/bionic_globals.h}}
}

@misc{android-linker-changes,
  author = {{Android Open Source Project}},
  title = {{Android} linker changes for {NDK} developers},
  note = {\url{https://android.googlesource.com/platform/bionic/+/refs/heads/main/android-changes-for-ndk-developers.md}}
}

@misc{dyld-libsystemhelpers,
  author = {{Apple}},
  title = {dyld: libdyld/LibSystemHelpers.h},
  note = {\url{https://github.com/apple-oss-distributions/dyld/blob/main/libdyld/LibSystemHelpers.h}}
}

@misc{glibc-bz11767,
  author = {John Reiser},
  title = {Bug 11767: {RFE}: dlopen of in-memory {ET\_DYN} or {ET\_EXEC} object},
  howpublished = {glibc Bugzilla},
  year = {2010},
  note = {\url{https://sourceware.org/bugzilla/show_bug.cgi?id=11767}}
}

@misc{sergeev23dlmem,
  author = {Stas Sergeev},
  title = {{[PATCH v10 0/12]} implement dlmem() function},
  howpublished = {libc-alpha mailing list},
  year = {2023},
  month = apr,
  note = {\url{https://sourceware.org/pipermail/libc-alpha/2023-April/146866.html}}
}

@misc{alpine,
  title = {Alpine {Linux}},
  note = {\url{https://alpinelinux.org/about/}}
}

@misc{appimage-arch,
  title = {{AppImage} documentation: Architecture},
  note = {\url{https://docs.appimage.org/reference/architecture.html}}
}

@misc{pyinstaller-onefile,
  title = {{PyInstaller}: What {PyInstaller} Does and How It Does It},
  note = {\url{https://pyinstaller.org/en/stable/operating-mode.html}}
}

@misc{pyinstaller-bootloader,
  title = {{PyInstaller}: Advanced Topics: The Bootstrap Process in Detail},
  note = {\url{https://pyinstaller.org/en/stable/advanced-topics.html}}
}

@inproceedings{gaidis23fineibt,
  author = {Alexander J. Gaidis and Joao Moreira and Ke Sun and Alyssa Milburn and Vaggelis Atlidakis and Vasileios P. Kemerlis},
  title = {{FineIBT}: Fine-grain Control-flow Enforcement with Indirect Branch Tracking},
  booktitle = {International Symposium on Research in Attacks, Intrusions and Defenses (RAID)},
  year = {2023},
  note = {\url{https://doi.org/10.1145/3607199.3607219}}
}

@inproceedings{gaidis25nopoutng,
  author = {Alexander J. Gaidis and Jamie Gabbay and Joao Moreira and Vasileios P. Kemerlis},
  title = {{NOPoutNG}: Improving the Effectiveness of Hardware-assisted Control-flow Integrity via Dynamic Landing Pad Elision},
  booktitle = {Cyber Security Experimentation and Test Workshop (CSET)},
  year = {2025},
  note = {\url{https://doi.org/10.1109/ACSACW69556.2025.00062}}
}

\end{document}